# Deep neural network and perturbational-PSO for fast and rigorous training of an on-chip diffractive XOR logic gate

**Sanaz Zarei**
Sharif University of Technology, Tehran, Iran
szarei@sharif.edu

***Abstract*—Diffractive deep neural networks ($D^2NNs$) perform information processing wholly through the diffraction and interference of light. They have been emerged as analog artificial intelligence accelerators due to their passive low-power consumption, intrinsic parallelism and ultrafast processing. To address integration challenges and increase compatibility with photonic circuits, the on-chip realization of $D^2NNs$ has been suggested as an alternative to their bulky free-space implementation. Recent efforts have been dedicated to enable more flexible and sophisticated optical computing functions by realizing reconfigurable control strategies within $D^2NNs$. Also, optical logic gate computing has been studied as an alternative to their analogue optical computing capability. Any progress in such networks require a fundamental understanding of their computational capacity and the way to harness it. It is believed that the full capacity of $D^2NNs$ can be unlocked by the optical implementation of not only the inference but also the training. This work introduces a surrogate training framework that integrates a deep neural network model with a perturbation-based particle swarm optimization (PSO) algorithm to design an on-chip diffractive exclusive-OR (XOR) logic gate. Although backpropagation, as the primary algorithm for $D^2NN$ training, is straightforward in a digital computer, its optical realization remains challenging because of the difficulty in obtaining gradient information on a physical device. Here, the derivative-free perturbational particle swarm optimization algorithm is implemented for in-situ training after the neural network backpropagation training on the computer. The subsequent in-situ training stage helps to compensate for the errors caused by simulation-to-reality-gap as well as fabrication process variations, environmental fluctuations, and measurement system errors. The results indicate that the customized in-silico combined with in-situ training strategy converges significantly faster than alternative optimization algorithms. Compared with state-of-the-art diffractive logic gates, the presented XOR gate provides powerful programmability and a compact footprint of 10μm×15μm. Nonvolatile programmability is achieved through the integration of direct laser writing with a thin film of phase change material $Sb_2Se_3$.**

## 1. INTRODUCTION

Optical computing has gained significant attention as a promising alternative to conventional electronic computing, because it utilizes light for information processing [1]. This approach bypasses several inherent bottlenecks of electronic computing such as the limited speed of electron transport, excessive heat generation, and high power demands [1]. The broadband nature of light also inherently supports large-scale parallel processing [1]. Optical logic operations are situated at the heart of optical computing [2]. Considerable research attention has been directed toward developing compact photonic platforms capable of implementing optical logic gates with complete logic functionality [2]. Among all logic gates, exclusive-OR (XOR) logic gate represents a fundamental component in digital logic design, widely employed in arithmetic circuits or frequently used as a benchmark for evaluating emerging computational technologies [3].

Optical neural networks have enabled optical computing and formed a bridge between physical optics and artificial intelligence [4]. Their progress has largely followed three principal directions: Mach–Zehnder interferometer (MZI)–based architectures [5-7], wavelength division multiplexed systems using micro-ring resonators (MRR) [8-9], and diffractive deep neural networks ($D^2NNs$) [10-15]. $D^2NNs$ are optical computing platforms that use optical propagation, diffraction, and scattering to perform neural computations across a series of engineered layers, where each layer is designed to manipulate the amplitude, phase, and other optical properties of the propagating light, thereby establishing a densely interconnected optical network capable of parallel information processing [4]. They have been used to demonstrate a variety of tasks including image recognition [10-14], speech recognition [13], linear logic functions [2, 16-18], etc. Free space implementations of $D^2NNs$ generally encounter challenges in alignment and miniaturization [4]. Therefore, two-dimensional architectures were adopted to mitigate the misalignment issues and achieve compact footprints [4, 19]. Although $D^2NNs$ provide a powerful computational platform with a large number of trainable parameters, their practical utility remains constrained by the absence of reconfigurability.

Recently, direct laser writing on $Sb_2Se_3$ phase-change thin films has been suggested as a rapid, cost-effective, and straightforward strategy to create or reprogram on-chip $D^2NNs$ [14, 20-21]. Other related investigations have similarly exploited laser induced patterning of phase change materials to introduce reconfigurability into phase-change photonic platforms [22-27]. Beyond enabling dynamic control over optical functionalities, this approach provides an additional degree of freedom for addressing discrepancies between idealized numerical models and experimentally realized devices. In particular, localized post-fabrication adjustments can compensate for inaccuracies arising from modeling assumptions, fabrication imperfections, environmental variations, and measurement uncertainties. Exploiting these capabilities, however, requires a training framework that can incorporate experimental feedback and continuously refine the device's optical response.

Inspired by the earlier demonstrations of laser-reconfigurable phase-change photonic structures, a hybrid in-silico/in-situ training framework is introduced in which the phase patterns of hidden layers within an on-chip $D^2NN$ are optimized through a combination of in-silico error-backpropagation and in-situ perturbational particle swarm optimization (PSO). Using this dual-stage strategy, an on-chip diffractive XOR logic gate is realized. The resulting device occupies a remarkably compact footprint of 10µm×15µm, representing a substantial reduction relative to the state-of-the-art diffractive logic architectures [2, 16-18]. With minimal number of hidden layers and neurons, this design can be a significant step toward the realization of all-optical digital computing, a paradigm that, to the author’s belief, is expected to be the future’s mainstream optical computing technology, due to the fundamental scalability constraints that many optical architectures encounter. The presented configuration and optimization framework is not restricted to XOR functionality and can also be extended to realize other logic functions including basic logic gates (AND, OR, and NOT).

## 2. Results

The architecture for the on-chip diffractive XOR logic gate comprises a thin $Sb_2Se_3$ layer of 30nm thickness with a 200-nm-thick $SiO_2$ capping layer on top for $Sb_2Se_3$ environmental protection and oxidation suppression and an underlying 330-nm-thick $Si_3N_4$ waveguiding layer supported by a conventional oxidized silicon substrate [22]. The diffractive XOR is constructed from a sequence of phase-change metasurfaces, with each metasurface functioning as an individual computational layer. Every metasurface is composed of a one-dimensional array of amorphous $Sb_2Se_3$ (a-$Sb_2Se_3$) rods embedded within a crystalline $Sb_2Se_3$ (c-$Sb_2Se_3$) background [14]. The array is defined with a 500nm lattice period. The metasurfaces can be patterned and reconfigured through direct laser writing [22-27], enabling programmable modification of their response. Each individual a-$Sb_2Se_3$ rod acts as a meta-atom, corresponding to a single neuron in a $D^2NN$. Its geometrical dimensions, particularly its length and width, provide tunable design variables that can be optimized during the training process. As was demonstrated in [14], modifying these geometrical dimensions enables control over both the transmission phase and amplitude of an individual meta-atom under transverse-electric (TE) polarized guided-wave excitation at the wavelength of 1550nm. In particular, when the rod width is maintained at 400 nm, increasing its length from 300nm to 4µm produces a phase modulation exceeding $\pi/2$, while maintaining a transmission amplitude close to unity [14]. Based on this behavior, the lengths of the a-$Sb_2Se_3$ rods are adopted as the trainable parameters of the $D^2NN$. Their collective optimization allows the spatial phase and amplitude distributions of the output optical field to be engineered, thereby enabling the desired output wavefront to be generated.

An on-chip $D^2NN$ follows the same basic layout as a conventional artificial deep neural network, but it operates entirely through the physics of light. The system begins with an input layer, passes through several hidden layers, and ends at an output layer. The hidden layers are realized using phase-change metasurfaces, each composed of linearly arranged meta-atoms that function as weighted neurons. Each meta-atom (neuron) imposes a specific phase shift on the incoming light, and together they shape how the optical field propagates to the next layer. Because light naturally diffracts and interferes as it travels, these physical processes serve as the “connections” between neurons, replacing electronic computation with optical wave interactions. Before entering the system, the logical inputs are preprocessed, transformed into vector form, and encoded into the amplitude profile of the light injected at the input layer, effectively turning the logical inputs into an optical signal. The output layer consists of two detection zones positioned in a linear array to measure the intensity of the transmitted light and determine the network’s logical output. Training is performed numerically using an adjoint-based error-backpropagation algorithm that exploits angular spectrum (AS) wave propagation for optical modeling [28-29], followed by a perturbational particle swarm optimization which utilizes the 2.5D variational FDTD solver (varFDTD) in Lumerical Mode Solution for structural modeling [30]. In both trainings, the phase-change states of the meta-atoms are adjusted so that the optical transformations carried out by the metasurfaces match the desired logical operation. After training by AS, the logic gate’s performance is further validated by varFDTD, and after training by perturbational-PSO, Lumerical 3D FDTD is used to confirm that the finally-designed logic gate behaves as expected under full electromagnetic modeling.

The XOR logic gate module is built from three sequential phase-change metasurfaces, each containing an array of 20 meta-atoms, measuring 10µm in length. They are positioned with 5µm separations to ensure proper optical coupling. Once the optical signal passes through the final metasurface, the beam drifts another 5µm before arriving at the logic gate’s output layer, where two 1µm-width detection regions with 2µm center-to-center distance, capture the final response. The module has two logic inputs, each having a pair of spatially-separated physical inputs for the logical values “0” and “1”. The physical inputs are 1µm wide

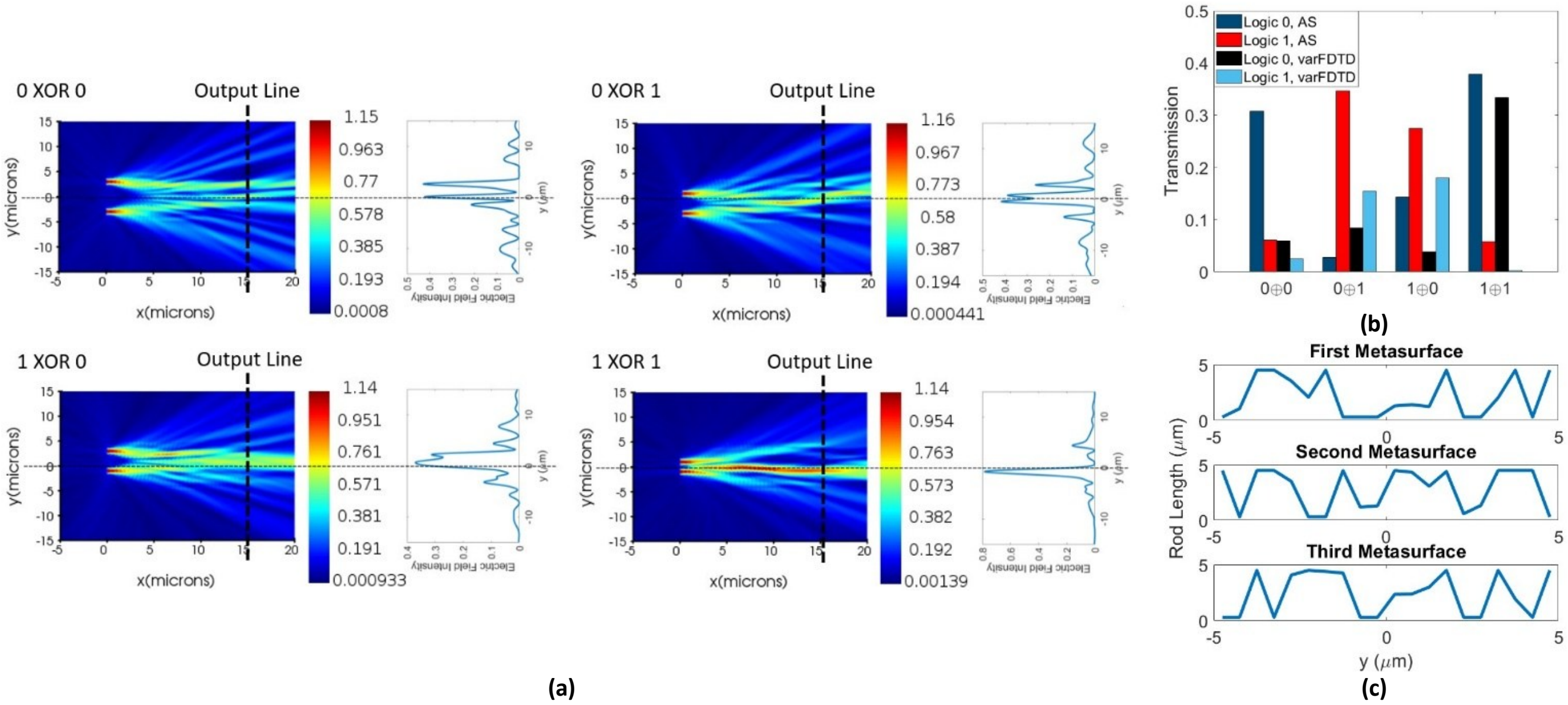

**Fig. 1** The designed diffractive XOR logic gate after error-backpropagation training, (a) the x-y view of the electric field distribution throughout the system and the output optical intensity measured at the output line of the gate for all XOR logic operations, (b) the output transmissions for each logic operation, calculated by angular spectrum (AS) wave propagation and validated by varFDTD, (c) the a-$Sb_2Se_3$ rod lengths through each metasurface within the designed system.

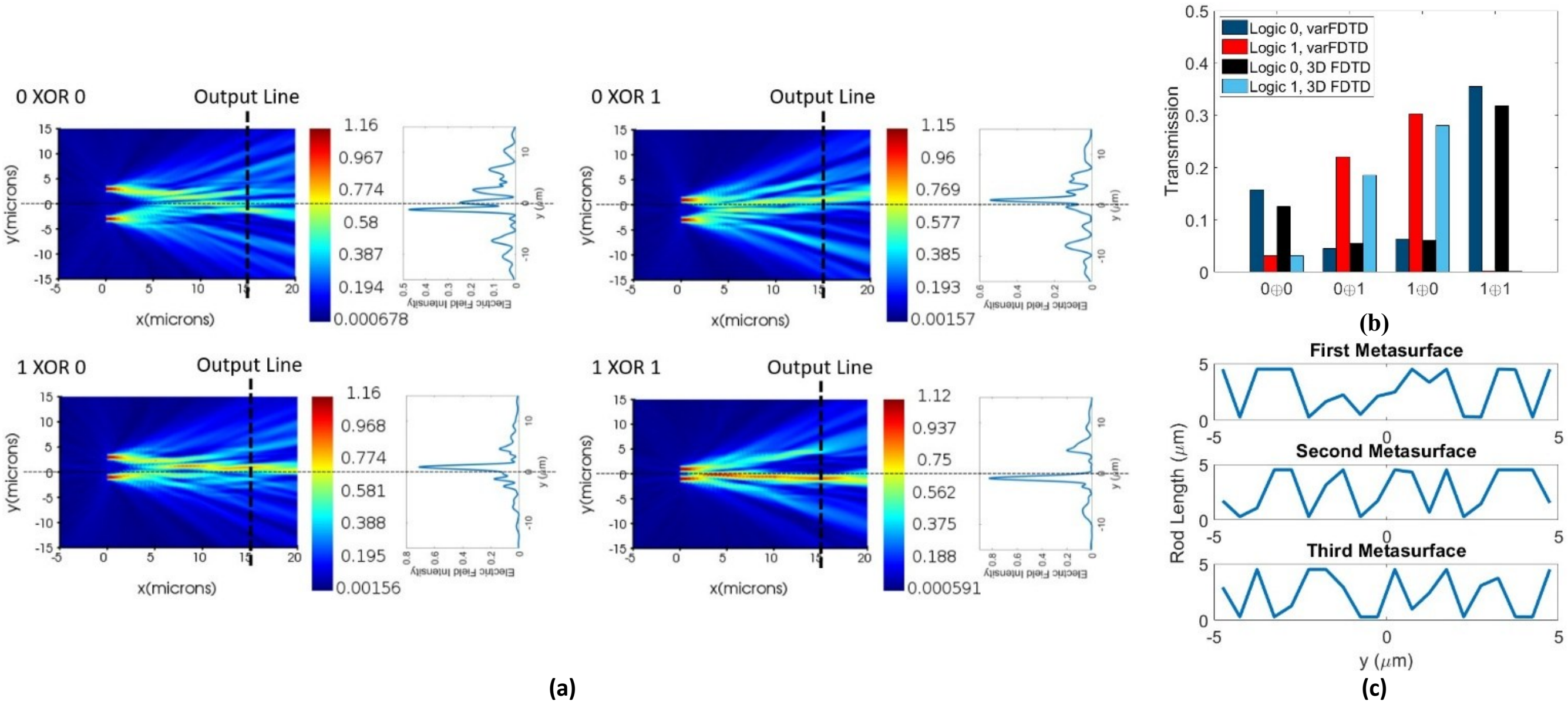

**Fig. 2** The designed diffractive XOR logic gate after PSO-based training, (a) the x-y view of the electric field distribution throughout the system and the output optical intensity measured at the output line of the gate for all XOR logic operations, (b) the output transmissions for each logic operation, calculated by varFDTD and validated by 3D FDTD, (c) the a-$Sb_2Se_3$ rod lengths through each metasurface within the designed system.

and their centers are 2μm distant, located immediately before the first metasurface. A one-dimensional input vector with 20 components (equal to the number of meta-atoms in each metasurface) is created for each combination of logic inputs. Figures 1 and 2 present the designed XOR logic gate after error-backpropagation and perturbational-PSO optimization, respectively. Figures 1(a) and 2(a) depict the spatial distribution of the electric field in the x-y plane, together with the output optical intensity measured at the output line of the designed XOR gate for all logic operations, Figures 1(b) and 2(b) are bar diagrams showing the transmission through the output detectors for all XOR logic operations, and Figures 1(c) and 2(c) presents the optimized length of a-$Sb_2Se_3$ rods within each metasurface. Both results illustrate the spatial evolution of the optical field throughout the system and its effective mapping onto the designated logic outputs. A comparison of the transmission characteristics obtained after the two training phases reveals that the co-optimized XOR gate delivers markedly more stable and reproducible output levels. In the bar graph

TABLE 1: CHARACTERISTICS SUMMARY OF THE TRAINED DIFFRACTIVE XOR LOGIC GATE.

| **Characteristics** | | **Values** | |
| --- | --- | --- | --- |
| Number of metasurfaces | | 3 | |
| Number of meta-atoms per metasurface | | 20 | |
| Number of design variables | | 60 | |
| Length of each on-chip metasurface | | 10µm | |
| Distance between the input layer and the first metasurface | | 0 | |
| Distance between two neighboring metasurfaces | | 5µm | |
| Distance between the last metasurface and the output layer | | 5µm | |
| Total device size | | 10µm×15µm | |
| Number of detectors | | 2 | |
| Length of each detector | | 1µm | |
| Center-to-center distance between two neighboring detectors | | 2µm | |
| Extinction ratio: | **After Error-Backpropagation** | **After Perturbational-PSO** | **Final Module** |
| $0 \oplus 0$ | 3.82dB | 7dB | 7.5dB |
| $0 \oplus 1$ | 2.65dB | 6.92dB | 13.5dB |
| $1 \oplus 0$ | 6.75dB | 6.79dB | 8.1dB |
| $1 \oplus 1$ | 21.2dB | 21.6dB | 17.3dB |

TABLE 2: THE HYPERPARAMETERS IN THE PERTURBATIONAL-PSO.

| **Swarm Size** | **Positions Bounds** | **Velocity Limits** | **Inertial Weight Coefficient** | **Cognitive and Social Coefficients** | **Total Number of Generations** | **Perturbation Range** |
| --- | --- | --- | --- | --- | --- | --- |
| 20 | $300nm \leq RL \leq 4.5\mu m$ | $-1\mu m \leq V \leq 1\mu m$ | 0.5 | 2 | 180 | $\{\Delta RL \in [-400nm, 400nm]\}$ |

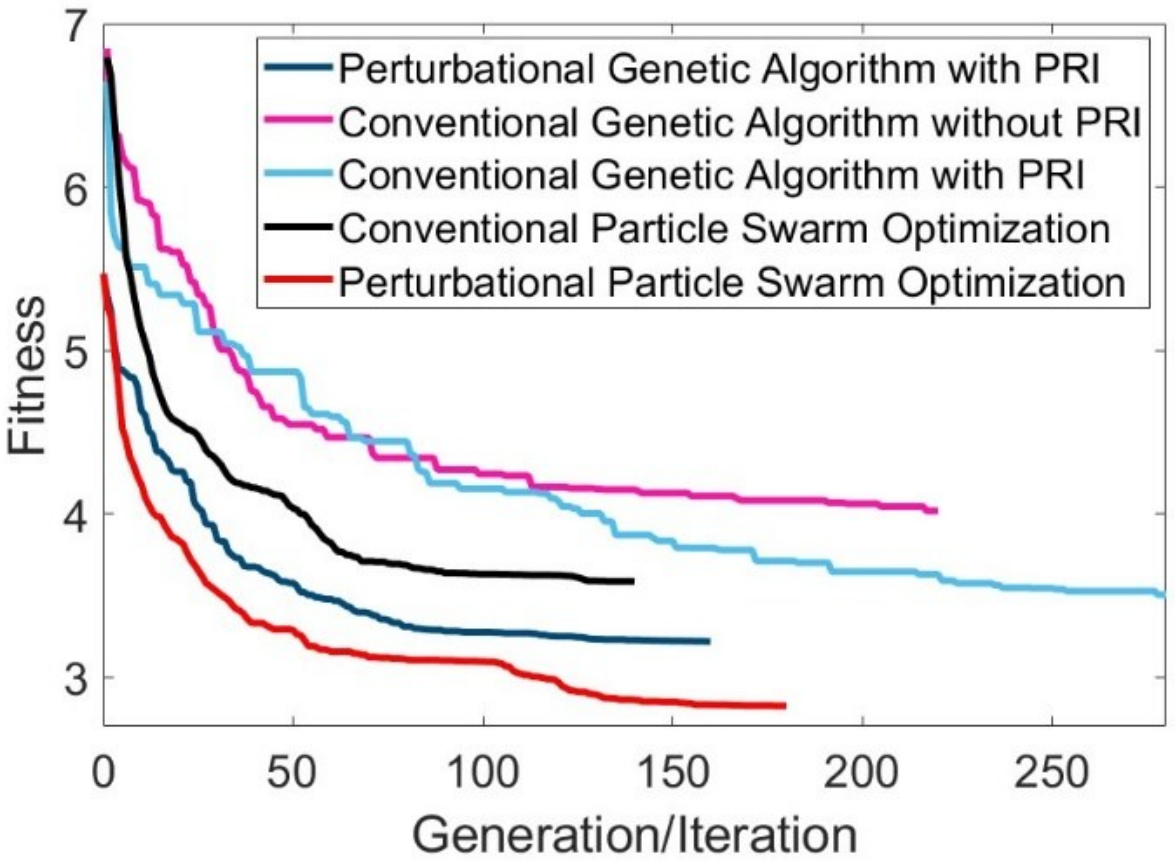

**Fig. 3** The fitness change versus iteration in perturbational-PSO-training of the presented diffractive XOR and comparison to other optimization algorithms like conventional PSO, conventional genetic algorithm with/without partial reinitialization (PRI), and perturbational genetic algorithm with PRI [31].

presented in Fig. 2(b), the logic states emerge with clear power separation, allowing the output to be extracted directly by applying a defined threshold power level. This indicates that the device’s operational behavior can be quantified through its optical power distribution rather than relying solely on a classification based interpretation [17]. A comprehensive summary of the principal design parameters and key performance metrics of the designed XOR logic gates is provided in Table 1. Table 2 summarizes the hyperparameters for perturbational-PSO. Particle swarm optimization is a metaheuristic optimization algorithm inspired by the social behavior of biological swarms, such as bird flocking or fish schooling. It is extensively employed to solve complex optimization problems with large search space by iteratively improving candidate solutions based on their own experience and the collective knowledge of the swarm. The perturbational PSO variant employed in this study differs from conventional PSO by incorporating a heuristic initialization strategy. Instead of random initialization, the search begins in the vicinity of a pre-optimized solution, which is perturbed to explore the surrounding solution space. In this work, the initial solution corresponds to the diffractive structure

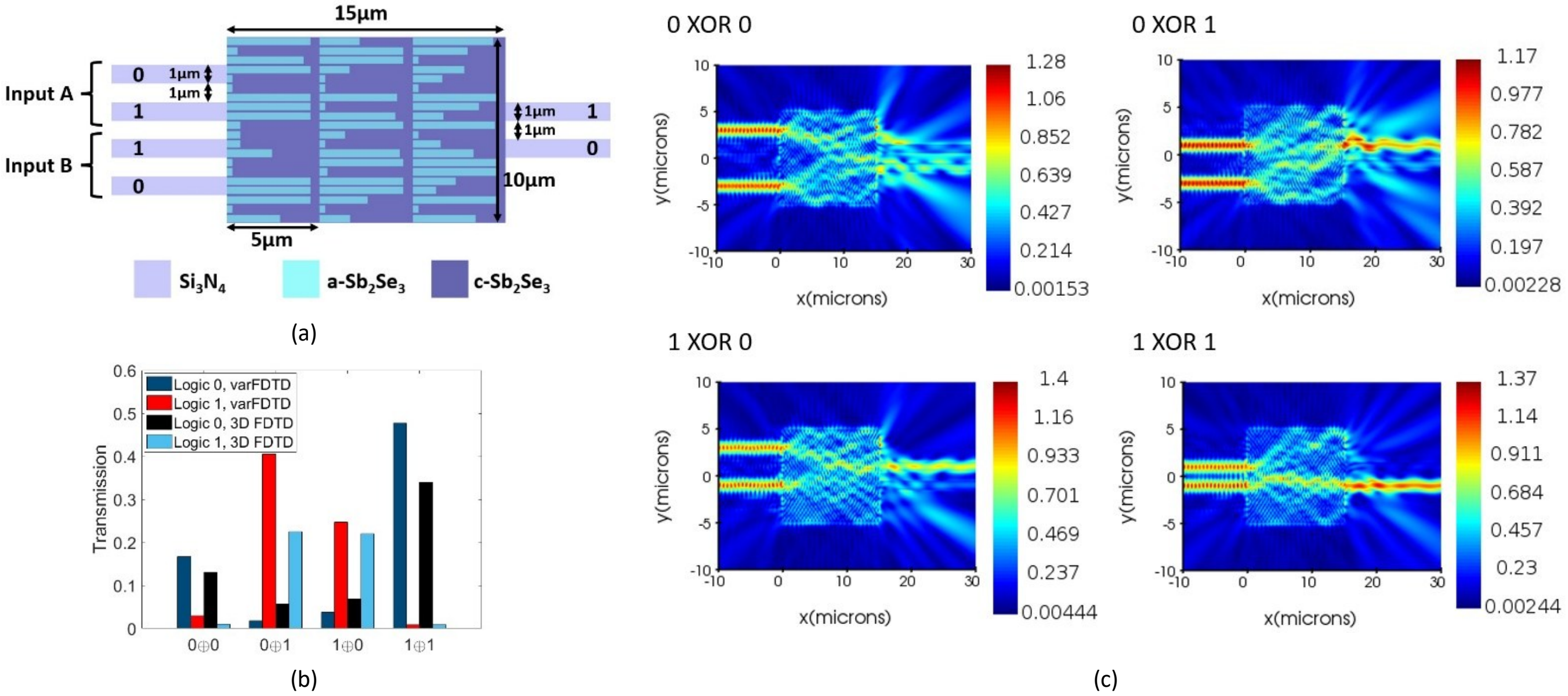

**Fig. 4** (a) A practical scheme for the realization of inputs excitation and outputs measurement for the presented diffractive XOR gate, (b) the x-y view of the electric field distribution within the configuration in (a) for all XOR logic operations, (b) the output transmissions for each logic operation, calculated by varFDTD and validated by 3D FDTD.

obtained through error-backpropagation training in a preceding optimization phase. Figure 3 compares the optimization performance of the presented perturbational-PSO in training the presented diffractive XOR logic gate with several alternative optimization approaches, including the perturbational genetic algorithm [32], conventional genetic algorithm, and conventional PSO. The results indicate that perturbational PSO exhibits faster convergence rate and yields a more optimal solution relative to other optimization methods. For all optimization algorithms, the fitness function is defined as the sum of the squared difference between the target and realized output intensities at the designated output line for all optical input signals [31, 33].

To further investigate the potential for miniaturizing the XOR gate and/or improving its performance, interlayer spacings of 3μm, 4μm, and 8μm are also examined within the presented hybrid optimization framework. For an interlayer spacing of 3 μm, the backpropagation training fails to produce a structure capable of complete XOR logic functionality, as further confirmed by varFDTD verifications. Furthermore, subsequent PSO treatment is also unable to sufficiently improve the performance such that required logic behavior can be recovered. At 4μm and 8μm interlayer spacings, the backpropagation training successfully generates structures with the desired performance, however, varFDTD verifications reveal an error in one of the XOR logic operations for each spacing. The errors in both cases have been compensated during the subsequent PSO training phase. Nevertheless, neither configurations could achieve a fitness value lower than that obtained for the presented design in Fig. 3.

Finally, the designed diffractive XOR structure is transferred to the configuration depicted in Fig. 4(a), which provides a practical scheme for inputs excitation and outputs measurement. The presence of the surrounding waveguide boundaries affects the designed performance, as is illustrated in the Fig. 4(c), which is expected to be improved by further PSO optimization applied directly to the presented architecture. Conducting perturbational-PSO within the final device configuration or packaging from the outset may further improve optimization efficiency, as it would inherently account for the influence of the surrounding waveguide boundaries during the training process. Fig. 4(b) presents a bar chart representation of the transmission levels at the entrance of the output waveguides for all possible XOR logic input combinations, and Table 2 lists the corresponding extinction ratios.

## 3. CONCLUSION

In conclusion, this work presents the design and optimization of a diffractive XOR logic gate based on a hybrid training framework that integrates error-backpropagation training with gradient-free perturbational particle swarm optimization (PSO). The proposed approach exploits the computational efficiency of backpropagation to obtain an initial device configuration, followed by perturbational PSO to refine the structure and further improve its performance. By centering the PSO search around the backpropagation-trained solution, the proposed strategy effectively reduces the search space and accelerates convergence toward an optimized device layout. This efficient and reliable training framework provides a promising pathway for combined in-silico/in-situ training of diffractive elements, supporting future development of adaptive and reconfigurable photonic computing systems. XOR logic functionality is employed as a representative benchmark, given its foundational role in deep logic gate networks and its relevance for evaluating nonlinear transformation capability in neural networks, however, the presented configuration and optimization framework can easily be extended to realize other logic functions. Among the configurations examined, the selected interlayer spacing and optimization sequence yielded the most robust XOR performance, with perturbational PSO improving extinction ratios beyond what backpropagation alone could achieve. These results underscore the utility of hybrid optimization strategies for advancing high performance diffractive components.

# Statements & Declarations

## Funding

The author declares that no funds, grants, or other support were received during the preparation of this manuscript.

## Competing Interests

The authors have no relevant financial or non-financial interests to disclose.

## Author Contributions

S. Z. performed the study conception and design, collected and analyzed the data, accomplished analytical and FDTD simulations, analyzed the results, and wrote the manuscript.

## Data Availability

The datasets generated during and/or analyzed during the current study are available from the corresponding author on reasonable request.

## Ethics declarations

This article does not contain any studies involving animals or human participants.